\documentclass[prl,longbibliography,aps,reprint,showpacs,raggedbottom,nofootinbib,superscriptaddress,floatfix]{revtex4-2}

\usepackage{graphicx}
\usepackage{dcolumn}
\usepackage{bm}
\usepackage{hyperref}
\usepackage{gensymb}
\usepackage{siunitx}
\usepackage{color}
\usepackage{array}
\usepackage{booktabs}

\begin{document}

\title{Rydberg excitons in shape-controlled Cu$_2$O microcrystals grown by hydrothermal reduction}

\author{Santiago Sanchez}
\affiliation{Univ Toulouse, INSA Toulouse, CNRS, LPCNO, Toulouse, France}
\author{Poulab Chakrabarti}
\affiliation{Univ Toulouse, INSA Toulouse, CNRS, LPCNO, Toulouse, France}
\author{Xiang Long}
\affiliation{Univ Toulouse, INSA Toulouse, CNRS, LPCNO, Toulouse, France}
\affiliation{State Key Laboratory of Precision Measurement Technology and Instruments, Department of Precision Instrument, Tsinghua University, Beijing,  
China}
\author{Maxime Mauguet}
\affiliation{Univ Toulouse, INSA Toulouse, CNRS, LPCNO, Toulouse, France}
\author{Xavier Marie}
\affiliation{Univ Toulouse, INSA Toulouse, CNRS, LPCNO, Toulouse, France}
\affiliation{Institut Universitaire de France, Paris, France}
\author{Hong-Hua Fang}
\affiliation{State Key Laboratory of Precision Measurement Technology and Instruments, Department of Precision Instrument, Tsinghua University, Beijing,  
China}
\author{Lise-Marie Lacroix}
\affiliation{Univ Toulouse, INSA Toulouse, CNRS, LPCNO, Toulouse, France}
\affiliation{Institut Universitaire de France, Paris, France}
\author{Pierre Fau}
\affiliation{Univ Toulouse, INSA Toulouse, CNRS, LPCNO, Toulouse, France}
\author{Thomas Boulier}
\email{boulier@insa-toulouse.fr}
\affiliation{Univ Toulouse, INSA Toulouse, CNRS, LPCNO, Toulouse, France}

\begin{abstract}
Rydberg excitons in cuprous oxide (Cu$_2$O) are extraordinary quantum objects that reach micron sizes and require extremely pure crystals, which so far are mostly natural and rare. Synthetic routes currently rely on oxidation of copper or growth above $1000~\si{\celsius}$, and the resulting crystals must be cut, thinned and polished, or remain bound to a substrate with little control over their shape. We introduce a bottom-up route in which Cu$_2$O microcrystals are grown by reduction of Cu$^{2+}$ in a hydrothermal environment of up to $180~\si{\celsius}$, followed by a gentle annealing at $250-300~\si{\celsius}$. The synthesis yields free-standing single crystals with selectable morphology (cubes, truncated octahedra, octahedra), sizes of $1-100~\si{\micro\meter}$ and optically flat facets. Annealing reduces defect-activated Raman modes and the photoluminescence background near the 1S exciton, and the deep-level photoluminescence is dominated by the same band as in natural crystals, which points to similar growth conditions. At cryogenic temperature, annealed crystals routinely show the yellow $nP$ series up to $n=4$ in photoluminescence, photoluminescence excitation and absorption, and up to $n=7$ in absorption on the best crystal, where 6P is clearly resolved and a weak 7P line marks the end of the series. The 1S orthoexciton line shows no strain-induced splitting and the $P$ lines no field-induced splitting. Because the crystal shape, size and exposed facets are set during growth, and the crystals can be deposited onto a substrate as done here, this route provides Rydberg-grade Cu$_2$O that could be integrated into cavities and photonic structures without mechanical processing.
\end{abstract}

\maketitle

\section{Introduction}

Rydberg atoms have become a leading platform for quantum science. Their size grows as $n^2$, where $n$ is the principal quantum number, leading to interactions scaling as $n^{11}$. They become so large that they reach microns in size and interact so much that a single excitation blocks the excitation of its neighbors over tens of microns. This Rydberg blockade underlies quantum gates between atoms~\cite{saffman2010quantum}, now scaled up to programmable processors with hundreds of qubits~\cite{bluvstein2024logical}, as well as optical nonlinearities at the single-photon level~\cite{peyronel2012quantum} and photon-photon quantum gates~\cite{tiarks2019photon}. These systems, however, require laser-cooled atoms in ultrahigh vacuum, which limits their miniaturization and their integration with photonic circuits.

Rydberg excitons in cuprous oxide (Cu$_2$O) are a solid-state analogue. Their yellow series has been resolved up to $n=30$~\cite{kazimierczuk2014giant,heckotter2025millikelvin,versteegh2021giant}, with micron-sized wavefunctions and the same giant interactions as atoms~\cite{assmann2020semiconductor,walther2018giant,morin2022self}. Rydberg exciton-polaritons in microcavities~\cite{orfanakis2022rydberg,makhonin2024nonlinear}, nanostructured crystals~\cite{paul2024local} and measurements of exciton coherence~\cite{chakrabarti2025direct} make them a novel, promising route towards integrated Rydberg quantum optics.

However, this prospect is currently limited by the material. High-$n$ states are extremely sensitive to charged impurities, which broaden the lines and set the highest observable state $n_{max}$~\cite{kruger2020interaction,heckotter2020experimental,bergen2023large,heckotter2023neutralization,morin2024large}. Nearly all experiments rely on macroscopic natural crystals, and the highest quality samples are from now-depleted mines. Their quality varies from sample to sample and within a single sample~\cite{morin2024large}, which must be oriented, cut and polished before use. Therefore, a reproducible synthetic route, ideally yielding crystals already shaped for integration, is needed for Rydberg exciton-based quantum technologies.

\begin{figure*}[t]
\begin{center}
  \includegraphics[width=1\linewidth]{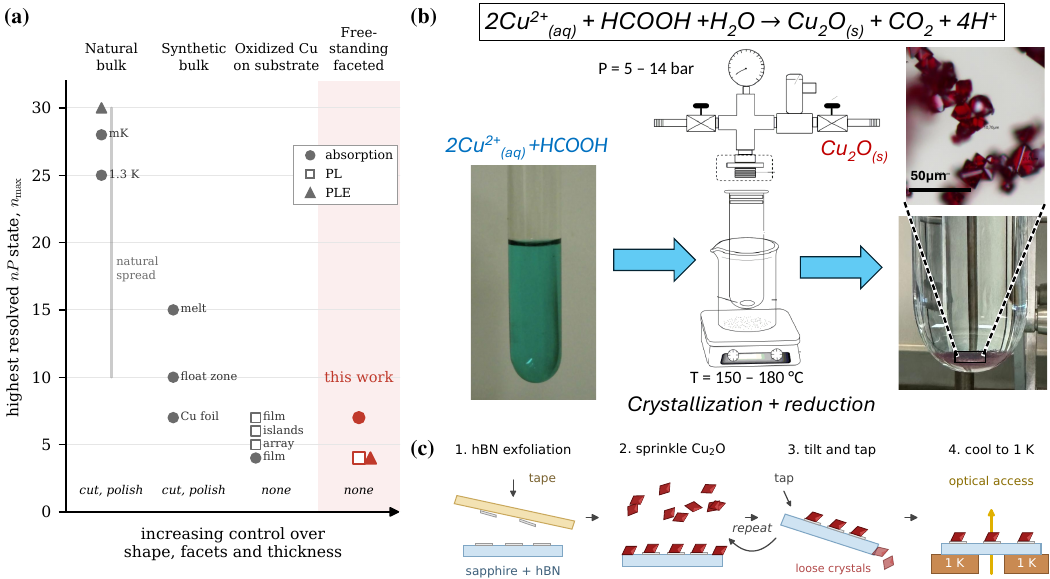}
  \caption{\textit{Synthetic routes and hydrothermal reduction}. (a) Highest $nP$ state reported for each route to Rydberg-grade Cu$_2$O, grouped by sample form, with the post-growth processing needed before optical experiments. Natural crystals: absorption at $1.3~\si{\kelvin}$~\cite{kazimierczuk2014giant} and at millikelvin temperatures~\cite{heckotter2025millikelvin}, PLE~\cite{versteegh2021giant}; the gray bar indicates the spread between natural samples~\cite{zervos2026rydberg,heckotter2025temperature}. Synthetic bulk: melt growth (1980 crystal)~\cite{heckotter2025temperature,loison1980progress}, float zone~\cite{lynch2021rydberg} and oxidized Cu foil~\cite{zervos2026rydberg}. Oxidized Cu on a substrate: islands~\cite{steinhauer2020rydberg}, films~\cite{delange2023highly} and arrays~\cite{barua2025bottom}. (b) Hydrothermal reduction route. A Cu$^{2+}$ solution (blue) is heated in a sealed pressure vessel, where Cu$^{2+}$ is reduced by formic acid [Eq.~(\ref{eq:reaction})] and Cu$_2$O crystallizes (red). Photographs show the precursor solution, the product at the bottom of the vessel and an optical micrograph of octahedral crystals. (c) Mounting for cryogenic spectroscopy. Exfoliated hBN flakes are deposited on a sapphire plate with tape, Cu$_2$O crystals are sprinkled on the plate, and loose crystals are removed by tilting and tapping the plate; the last two steps are repeated until enough isolated crystals adhere to hBN flakes.}
  \label{fig1}
  \vspace{-0.5cm}
\end{center}
\end{figure*}

Several synthetic routes have been explored, as summarized in Fig.~\ref{fig1}. A crystal grown from the melt in 1980~\cite{loison1980progress} shows Rydberg excitons up to $n=15$, together with even-parity lines activated by charged-impurity fields~\cite{heckotter2025temperature}, and the optical float-zone technique has yielded $n=10$~\cite{lynch2021rydberg}. Thermal oxidation of copper foils, followed by annealing above $1000~\si{\celsius}$ and polishing, recently reached $n=7$~\cite{zervos2026rydberg}. In all these bulk routes, the crystal must be oriented, cut, thinned and polished before optical experiments. Cu$_2$O is brittle, which limits the accessible thickness and adds surface damage. The oxidation route also produces Kirkendall voids~\cite{zervos2025very} and compressive strain of about $0.5\%$, together with built-in electric fields that split the $P$ lines from $n=4$~\cite{zervos2026rydberg}. Alternatively, oxidation of thin copper layers produces microcrystals, films and arrays directly on a substrate, with Rydberg excitons up to $n=5-7$~\cite{steinhauer2020rydberg,delange2023highly,barua2025bottom}. Their position can be set by lithography, but their shape, size, exposed facets and orientation are dictated by the oxidation kinetics.

In this article, we take the opposite approach and grow Cu$_2$O by chemical reduction of a Cu$^{2+}$ solution in a hydrothermal environment. Solution growth of Cu$_2$O with controlled morphology is well established in materials chemistry~\cite{zhao2008hydrothermal}, but to our knowledge it had not produced crystals suitable for Rydberg exciton physics. We show that hydrothermal growth followed by a gentle annealing yields free-standing, faceted single crystals in which the yellow $nP$ series is resolved up to $n=7$ on the best crystal. We first describe the synthesis and the characterization methods. We then show how the morphology is controlled, how annealing improves the structural and optical signatures of the crystals, and finally how the Rydberg series of individual crystals compares with a natural reference.

\begin{table}[t]
  \caption{\label{tab:exp_params}Synthesis parameters for the three morphologies: cubes (C), truncated octahedra (TO) and octahedra (O).}
  \setlength{\tabcolsep}{2.5pt}
  \begin{tabular*}{\columnwidth}{@{\extracolsep{\fill}}lccccccc@{}}
    \hline\hline
    & EtOH & H$_2$O & Cu(NO$_3$)$_2$ & HCOOH & $T$ & $t$ & NH$_4$OH \\
    & (mL) & (mL) & (mg) & (mL) & (\si{\celsius}) & (min) & (\si{\micro\liter}) \\
    \hline
    C  & 23 & 7 & 228 & 1   & 180 & 49  & 500 \\
    TO & 23 & 7 & 225 & 0.6 & 150 & 360 & 0 \\
    O  & 23 & 7 & 223 & 3   & 180 & 120 & 0 \\
    \hline\hline
  \end{tabular*}
\end{table}

\begin{figure*}[t]
\begin{center}
  \includegraphics[width=1\linewidth]{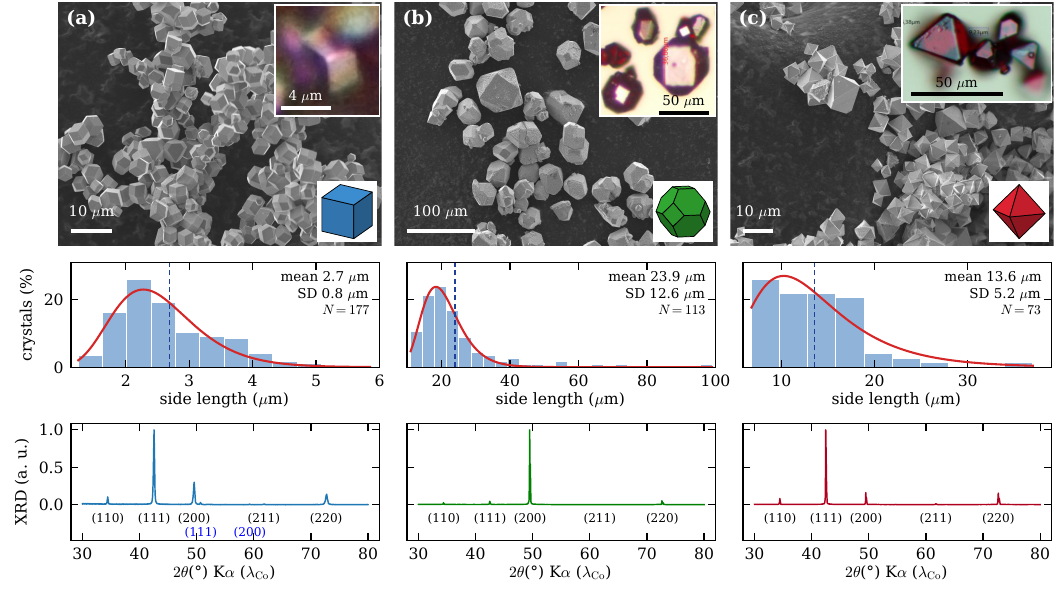}
  \vspace{-0.9cm}
  \caption{\textit{Morphology control}: (a) cubes, (b) truncated octahedra and (c) octahedra. Top: SEM images, with an optical micrograph (top right) and the ideal crystal shape (bottom right) as insets. The gray levels of the three SEM images are adjusted linearly to the same background and highlight levels. Middle: size distributions measured on SEM images, with lognormal fits (red) and mean (dashed line); $N$ is the number of crystals. Bottom: powder XRD (Co K$\alpha$), normalized to the strongest diffraction peak. Black labels mark the Cu$_2$O reflections and blue labels (a) those of metallic Cu, taken from international databases (JCPDS 05-0667 and 04-0836, respectively).}
  \label{fig2}
  \vspace{-0.5cm}
\end{center}
\end{figure*}

\section{Experimental Methods}

\textbf{Synthesis} - Cu$_2$O is obtained by reduction of Cu$^{2+}$ by formic acid,
\begin{equation}
2\,\mathrm{Cu^{2+}_{(aq)}} + \mathrm{HCOOH} + \mathrm{H_2O} \rightarrow \mathrm{Cu_2O_{(s)}} + \mathrm{CO_2} + 4\,\mathrm{H^+},
\label{eq:reaction}
\end{equation}
where each formic acid molecule supplies the two electrons needed to reduce two Cu$^{2+}$ ions to Cu$^{+}$, as sketched in Fig.~\ref{fig1}(b). Cu(NO$_3$)$_2\cdot$2.5H$_2$O ($\sim 220~\si{\milli\gram}$) is dissolved in an ethanol-water mixture ($30~\si{\milli\liter}$ in total) with formic acid ($0.6-3~\si{\milli\liter}$) and, for cubes, NH$_4$OH as stabilizer (Table~\ref{tab:exp_params}). For octahedra, the volume fractions of ethanol, water and formic acid are $70$, $21$ and $9\%$, respectively. The solution is sealed in a Fischer-Porter bottle evacuated to $-1~\si{bar}$ (relative pressure) and immersed in an oil bath preheated to $150-180~\si{\celsius}$ for $49-360~\si{\minute}$. Nucleation and growth take place in this reaction medium, leading to crystals exposing low-index facets, whose stability can be tuned by the addition of stabilizing agents. The crystals are then washed twice in ethanol to remove the residual solution, and dried under vacuum.

\textbf{Annealing} - Crystals are annealed at $250-300~\si{\celsius}$ for $24$ to $111~\si{\hour}$, under pure Ar, Ar with $5\%$ O$_2$ or N$_2$ with $20\%$ O$_2$ (Table~\ref{tab:anneal_params}), with temperature ramps of $5~\si{\celsius\per\minute}$. This temperature is far below the $1000-1160~\si{\celsius}$ used to anneal oxidized or float-zone crystals, and slow ramps reduce the formation of intermediate phases during cooling~\cite{chang2013removal,zervos2025very,zervos2026rydberg}.

\textbf{Room-temperature characterization} - The size and shape of the crystals are characterized by optical microscopy and scanning electron microscopy (SEM, JEOL JSM-7800F). Their structure is characterized by X-ray diffraction (XRD, Malvern Panalytical Empyrean) with Co K$\alpha$ radiation ($\lambda=1.789~\si{\angstrom}$) in Bragg-Brentano geometry, on a powder deposited on a flat holder, and by Raman spectroscopy with a linearly polarized $532~\si{\nano\meter}$ laser (Cobolt 08-DPL), a $\times 50$ objective and $3~\si{\milli\watt}$ on the sample. The facet topography is measured by optical profilometry (Filmetrics Profilm3D). Neither XRD nor Raman spectroscopy detects CuO after annealing.

\textbf{Cryogenic spectroscopy} - Individual crystals from several batches are placed on a $0.5~\si{\milli\meter}$ thick single-crystal sapphire plate, chosen for its thermal conductivity, using exfoliated hexagonal boron nitride (hBN) as an adhesive layer that sticks to both sapphire and Cu$_2$O. See Fig.~\ref{fig1}(c) and the Supplemental Material for details. The plate is cooled down to $1.2~\si{\kelvin}$ in a closed-cycle cryostat (Optidry 250). A natural crystal (\{100\}-oriented, $\sim 80~\si{\micro\meter}$ thick) is mounted on the same holder and serves as a reference throughout. Photoluminescence (PL) is excited by a continuous-wave (CW) laser at $532~\si{\nano\meter}$. The PL spectra of the Rydberg series [Fig.~\ref{fig5}(a)] were recorded on a different setup at Tsinghua University, at milliwatt excitation powers, on crystals glued with Norland Optical Adhesive (NOA63). This adhesive gives a slightly better thermal contact than hBN, but induces strain, visible as a splitting of the 1S line. In photoluminescence excitation (PLE), a CW tunable laser (C-WAVE, H\"UBNER Photonics) is tuned across the yellow $nP$ resonances with its power locked to a constant value, and the 1S emission intensity recorded on the spectrometer is used as the observable. Absorption is measured with a laser-driven broadband white-light source focused to a $5-10~\si{\micro\meter}$ spot, smaller than the crystals' probed surfaces, so that individual crystals can be probed. The processing of the absorption spectra is described in the Supplemental Material. The absorption spectra are recorded with a $500~\si{\milli\meter}$ focal length spectrometer and a 1200~lines/mm grating. Near $571~\si{\nano\meter}$, this corresponds to a resolution of $25-45~\si{\micro\electronvolt}$, sufficient to resolve $n=10$ in natural crystals. This is well below the spacing between the $6P$ and $7P$ states ($\sim 0.7~\si{\milli\electronvolt}$), but far above the intrinsic linewidth of the 1S orthoexciton, which we therefore do not analyze. The sub-gap (defect) PL is recorded with a 300~lines/mm grating.

\section{Results and Discussion}

\textbf{Morphology control} - By adjusting the synthesis parameters listed in Table~\ref{tab:exp_params}, we obtain three morphologies with high selectivity: cubes, truncated octahedra and octahedra, as shown in Fig.~\ref{fig2}. The presence of NH$_4$OH favors \{100\} facets (cubes) and its absence favors \{111\} facets (octahedra)~\cite{zhao2008hydrothermal}. Truncated octahedra are obtained by tuning the composition of the solution: a lower formic acid content lowers the surface energy of the \{100\} planes relative to the \{111\} planes, and thus the ratio $R=v_{\langle 100\rangle}/v_{\langle 111\rangle}$ of the growth rates along these directions, which sets the degree of truncation~\cite{xu2006shape,wang2015shape}. Powder XRD only shows the reflections of cubic Cu$_2$O for truncated octahedra and octahedra, while the cube batch shows weak (111) and (200) reflections of metallic Cu, attributed to over-reduction of the precursor. Metallic Cu has no first-order Raman signal.

The relative intensities of the Cu$_2$O reflections differ strongly between morphologies: (111) dominates for octahedra, while (200) dominates for truncated octahedra. In the Bragg-Brentano geometry, only lattice planes parallel to the sample holder contribute, and faceted crystals deposited on a flat holder rest on one of their large facets. Octahedra, bounded by \{111\} facets, therefore enhance the (111) reflection, while crystals resting on \{100\} facets enhance the (200) reflection. The diffraction pattern thus acts as an ensemble measurement of the crystal morphology: reflections that do not belong to the dominant family originate from crystals of other shapes, from aggregates and fragments, or from crystals resting on a minority facet. XRD on single isolated crystals (not shown) confirms that they are single crystals with the expected facet orientation.

\textbf{Size statistics} - The size of the crystals is set by the morphology, as shown in the middle row of Fig.~\ref{fig2}. Cubes are the smallest, with a mean side length of $2.7\pm0.8~\si{\micro\meter}$, while octahedra reach $13.6\pm5.2~\si{\micro\meter}$ and truncated octahedra $24\pm13~\si{\micro\meter}$ (mean and standard deviation). All three distributions are well described by lognormal laws, as expected for growth from a solution, and the truncated octahedra show a tail extending to $100~\si{\micro\meter}$. For a given recipe, the growth time is the main parameter setting the size of the crystals. For Rydberg absorption spectroscopy, the size must remain small enough for the high-$n$ lines not to saturate, while being large enough to accommodate the probe spot. Octahedra, whose parallel \{111\} facets give a well-defined path between $\sim 5$ and $\sim 20~\si{\micro\meter}$, are therefore the crystals used in absorption below.

\begin{figure}[t]
\begin{center}
  \includegraphics[width=1\linewidth]{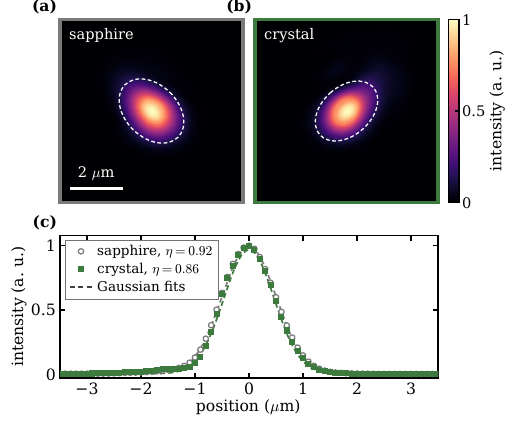}
  \vspace{-0.5cm}
  \caption{\textit{Optical quality of the facets} - Gaussian beam at $633~\si{\nano\meter}$ imaged in transmission (a) through the bare sapphire plate and (b) through an octahedron, each normalized to its maximum. Dashed ellipses: $1/e^2$ contours of two-dimensional Gaussian fits. The rotation of the spot between (a) and (b) results from the focus shift introduced by the crystal, combined with a residual astigmatism of the optics (see text). (c) Profiles integrated along the long axis of each spot, as a function of the position along the short axis, with the projected Gaussian fits (dashed). $\eta$ is the overlap between each image and its two-dimensional fit. The centers of both spots are saturated: the fits and $\eta$ use the unsaturated pixels only, and the saturated pixels are filled with the fit in (a,b).}
  \label{fig3}
  \vspace{-0.5cm}
\end{center}
\end{figure}

\begin{figure*}[t!]
\begin{center}
  \includegraphics[width=1\linewidth]{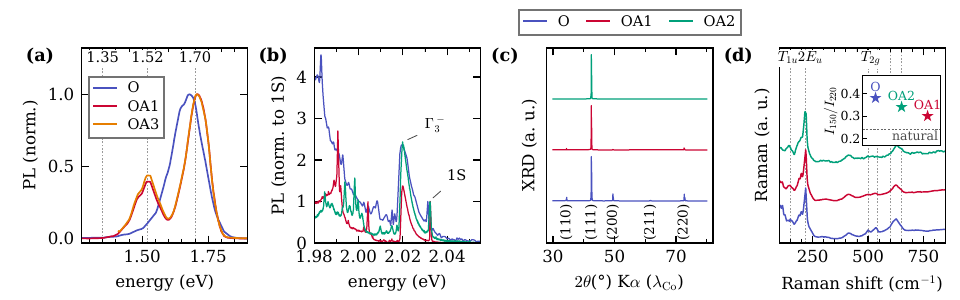}
  \caption{\textit{Effect of annealing}, for the non-annealed batch (O) and the annealing recipes of Table~\ref{tab:anneal_params}. (a) Sub-gap PL at $1-2~\si{\kelvin}$ of a non-annealed crystal and of crystals annealed with recipes OA1 and OA3, normalized to their maximum. (b) Low-temperature 1S photoluminescence before and after annealing, normalized to the 1S line. (c) Powder XRD of octahedral crystals at room temperature, on the same holder, before (O) and after annealing (OA1, OA2); patterns normalized and offset. (d) Raman spectra at room temperature with the main mode assignments. Inset: ratio $I_{150}/I_{220}$ for each sample; the dashed line marks the value of the natural crystal. (b)--(d) share the legend at the top.}
  \label{fig4}
  \vspace{-0.5cm}
\end{center}
\end{figure*}

\textbf{Optical quality of the facets} - Optical profilometry gives a root-mean-square (rms) height variation of about $250~\si{\nano\meter}$, integrated over lateral scales of $4-80~\si{\micro\meter}$ (see the power spectral density in Fig.~S1 of the Supplemental Material). This value describes the long-range topography of the facets, on scales much larger than the wavelength, and not their roughness on the scale relevant for optics, of the order of the wavelength in the crystal ($\lambda/n\approx 210~\si{\nano\meter}$). These short scales are below the lateral resolution of the profilometer. We therefore test them optically: no light scattering is observed from the facets, and a Gaussian laser mode transmitted through a crystal is not deformed. Figure~\ref{fig3} shows such a Gaussian beam at $633~\si{\nano\meter}$ at $2~\si{\kelvin}$, focused on the sample and imaged in transmission ($\times50$ objectives), comparing the mode through the bare sapphire plate and through an octahedron. The transmitted mode keeps its Gaussian shape: its intensity overlap with a fitted two-dimensional Gaussian is $\eta=0.86$, against $0.92$ for the reference, and the $1/e^2$ radii change by less than $7\%$. The main difference is the orientation of the slightly elliptical spot, which rotates by $86^\circ$. This is the signature of a residual astigmatism of the imaging optics combined with the focus shift introduced by the crystal. The facets are therefore optically flat, which enables transmission experiments without polishing, unlike bulk crystals, which must be cut and polished. This observation holds for both annealed and non-annealed crystals, showing that the surface quality is established at growth and preserved throughout annealing.

\begin{table}[b]
  \centering
  \caption{\label{tab:anneal_params} Annealing parameters to enhance crystalline structure of synthetic $Cu_2O$.}
  \renewcommand{\arraystretch}{1.5}
  \begin{tabular}{cccc}
    \textbf{Label} & \textbf{Atmosphere} & \textbf{Temp (\si{\celsius})} & \textbf{Time (h)} \\
    \hline
    \midrule
    OA1 & 100\% Ar & 300 & 111 \\
    OA2 & 5\% O2 - Ar & 250 & 24 \\
    OA3 & 20\% O2 - N2 & 250 & 24 \\
    \bottomrule
  \end{tabular}
\end{table}

\textbf{Effect of annealing} - Non-annealed crystals show clear signatures of point defects, which are reduced by annealing, as summarized in Fig.~\ref{fig4}. We compare a non-annealed octahedral batch (O) with the same batch after two annealing recipes (OA1 and OA2), listed in Table~\ref{tab:anneal_params}. The sub-gap PL was measured on crystals annealed with recipes OA1 and OA3.

After annealing, the XRD pattern of the octahedral powder, measured on the same holder, is dominated by the (111) reflection, while the (110), (200) and (220) reflections nearly vanish, as shown in Fig.~\ref{fig4}(c). Following the discussion above, this shows that nearly all diffracting crystallites now rest on a \{111\} facet, as expected for a population of well-formed octahedra. We attribute this change to the removal or transformation of minority crystallites, such as aggregates, irregular fragments or polycrystalline debris, rather than to a change of the exposed facets of individual octahedra, which would require substantial surface diffusion at $300~\si{\celsius}$.

The only first-order Raman-active phonon of a perfect Cu$_2$O crystal is the $T_{2g}$ mode near $515~\si{\centi\meter^{-1}}$. In practice, Cu$_2$O spectra are dominated by infrared-active and silent modes, an effect attributed to split copper vacancies breaking the local symmetry~\cite{sander2014correlation}. These forbidden lines are present even in natural crystals, so we use a relative figure of merit: the ratio between the infrared-active $T_{1u}$ line at $150~\si{\centi\meter^{-1}}$ and the second-order $2E_u$ line at $220~\si{\centi\meter^{-1}}$, measured with identical settings at room temperature. Figure~\ref{fig4}(d) shows the spectra and, in its inset, this ratio, which decreases from 0.38 in non-annealed crystals to 0.34 (OA2) and 0.30 (OA1) after annealing, approaching the value 0.24 measured on our natural reference with the same settings. This indicates a reduced density of symmetry-breaking point defects~\cite{sander2014correlation}.

The clearest effect of annealing is on the low-temperature PL near the 1S orthoexciton, shown in Fig.~\ref{fig4}(b). Non-annealed crystals show a broad emission rising towards low energies below $2.01~\si{\electronvolt}$, together with several sharp sub-gap lines. After annealing, this background is significantly suppressed and the spectrum is dominated by the $\Gamma_3^-$ phonon-assisted replica and the 1S orthoexciton line, as in natural crystals~\cite{frazer2015evaluation,morin2024large}. This agrees with previous reports of vacancy luminescence reduced by annealing~\cite{frazer2015evaluation,chang2013removal}.

Figure~\ref{fig4}(a) shows the sub-gap PL measured at $1-2~\si{\kelvin}$. In non-annealed crystals, it is dominated by a broad band peaking at $1.68~\si{\electronvolt}$, with a full width at half maximum of about $140~\si{\milli\electronvolt}$. Annealing narrows this band to about $100~\si{\milli\electronvolt}$ and shifts its maximum to $1.71~\si{\electronvolt}$, and a second band appears near $1.52~\si{\electronvolt}$. No emission is visible near $1.35~\si{\electronvolt}$. The $1.7~\si{\electronvolt}$ band is quenched above $\sim 150~\si{\kelvin}$ (Fig.~S2 of the Supplemental Material). Annealing in pure Ar (OA1) and in N$_2$ with $20\%$ O$_2$ (OA3) gives nearly identical spectra, which shows that these changes do not result from oxygen exchange with the atmosphere. The bands near $1.7$, $1.5$ and $1.35~\si{\electronvolt}$ are commonly assigned to doubly and singly charged oxygen vacancies and to copper vacancies, respectively, although these assignments have recently been questioned~\cite{brewin2026reevaluating}. Independently of their microscopic origin, the dominance of the $1.7~\si{\electronvolt}$ band and the absence of emission at $1.35~\si{\electronvolt}$ are characteristic of natural crystals~\cite{frazer2015evaluation,morin2024large}, whereas crystals grown by oxidation of copper show strong emission at $1.35~\si{\electronvolt}$~\cite{lynch2021rydberg} and weaker emission at $1.7~\si{\electronvolt}$~\cite{steinhauer2020rydberg}. This may indicate that our growth shares low-oxygen, low-temperature conditions with the growth of natural crystals.

\begin{figure}[!t]
\begin{center}
  \includegraphics[width=1\linewidth]{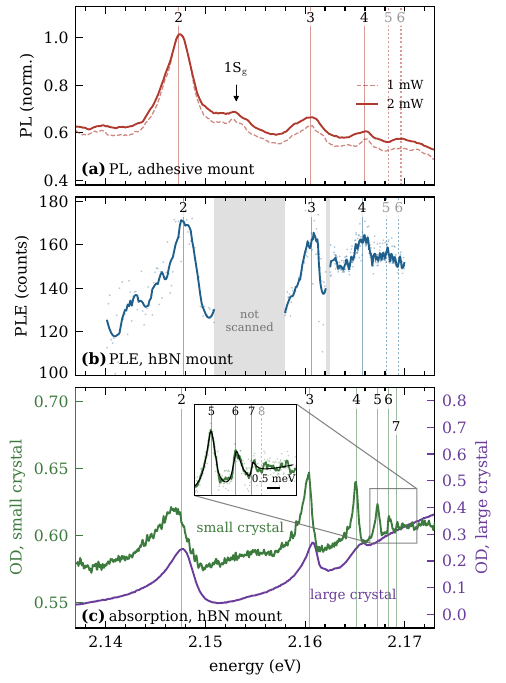}
  \caption{\textit{Rydberg excitons in annealed crystals}. (a) PL of crystals mounted with optical adhesive (NOA63), recorded at Tsinghua University at $2~\si{\milli\watt}$ (solid) and $1~\si{\milli\watt}$ (dashed) of $532~\si{\nano\meter}$ laser power, each normalized to its 2P maximum. The arrow marks the green 1S exciton~\cite{schweiner2017even}. (b) PLE of a crystal mounted on hBN, at $100~\si{\micro\watt}$, detected on the 1S emission. Dots: raw data; lines: smoothing of each scan segment; gray areas were not scanned. (c) Absorption of our best crystal ($\sim 6~\si{\micro\meter}$ size, left scale), and of a larger crystal representative of most crystals ($\sim 20~\si{\micro\meter}$, right scale), mounted on hBN and measured with white light. Inset: zoom on the high $n$ region of the small crystal. Dots: data, green line: smoothing, black line: Toyozawa fit of 4P to 7P. Dashed line: expected 8P energy. Solid vertical lines: fitted 2P to 4P energies in (a,b), and resonance energies from Toyozawa line fits of the small crystal in (c). Dashed lines in (a,b): expected 5P and 6P energies.}
  \label{fig5}
  \vspace{-0.5cm}
\end{center}
\end{figure}

\textbf{Rydberg excitons} - Annealing is a prerequisite for Rydberg excitons in our crystals: in non-annealed crystals, only the 1S emission is detectable in the best crystals and no $nP$ line is observed. The hBN layer leaves the crystals mechanically free and the crystals themselves grow at comparatively low temperature, without any substrate. Accordingly, the 1S orthoexciton line of crystals mounted on hBN shows no splitting at our resolution, whereas crystals glued with optical adhesive (NOA63) show a clear strain-induced splitting. Since non-hydrostatic strain lifts the threefold degeneracy of the orthoexciton by about $30~\si{\micro\electronvolt\per\mega\pascal}$~\cite{steinhauer2020rydberg}, the unresolved splitting bounds the residual stress to $\sim 1~\si{\mega\pascal}$, i.e. a strain below $10^{-4}$ for a Young's modulus of $24~\si{\giga\pascal}$~\cite{kruger2018waveguides}. This contrasts with oxidized copper foils, which are compressively strained by $\sim 0.5\%$~\cite{zervos2026rydberg}. The price of this soft contact is a limited thermal conductance. Using the temperature-dependent shift of the 1S line as a thermometer, we find that a crystal remains below $\sim 16~\si{\kelvin}$, the sensitivity limit of this thermometer, up to $10~\si{\micro\watt}$, and reaches $\sim 16~\si{\kelvin}$ at $30~\si{\micro\watt}$ and more than $30~\si{\kelvin}$ at milliwatt powers (Figs.~S3 and S4 of the Supplemental Material). Absorption and PLE spectra are therefore recorded at low power. The PL spectra of Fig.~\ref{fig5}(a), recorded at milliwatt powers on another setup (see Methods), correspond to warmer crystals, despite the better thermal contact of the adhesive.

We probe individual crystals at low temperature with three complementary techniques, as shown in Fig.~\ref{fig5}. These measurements cannot be performed on the same crystal: PL, PLE and absorption are recorded on different crystals, grown with the same recipe but, unless otherwise stated, from different batches. In absorption, the white-light spot is placed at the center of an octahedron, where two opposite and parallel \{111\} facets overlap. The probed thickness is therefore set by the crystal geometry. In the PL and PLE spectra of Fig.~\ref{fig5}(a) and (b), the 2P, 3P and 4P lines are clearly resolved, with fitted energies of $2.1473$, $2.1606$ and $2.1660~\si{\electronvolt}$ in PL and $2.1478$, $2.1607$ and $2.1657~\si{\electronvolt}$ in PLE. The $\sim 0.5~\si{\milli\electronvolt}$ difference at 2P may reflect the strain induced by the adhesive. The PL also shows a weak line at $2.1531~\si{\electronvolt}$, which we attribute to the even-parity green 1S exciton, observed at $2.1544~\si{\electronvolt}$ in natural crystals~\cite{schweiner2017even}. Beyond 4P, the PL shows a weak and unresolved shoulder around the expected 5P and 6P positions, and the PLE signal-to-noise ratio does not allow a clear identification, so that PL and PLE resolve the series up to $n=4$. 

In absorption as well, most crystals show the series up to $n=4$, which is representative of our crystals, as illustrated by the larger crystal of Fig.~\ref{fig5}(c) (right scale). Higher states appear on occasion. Our best crystal, a small crystal of about $6~\si{\micro\meter}$ whose absorption is shown on the left scale of Fig.~\ref{fig5}(c), clearly shows 5P and 6P, and a 7P line that is weak but statistically significant, as seen in the zoom of Fig.~\ref{fig5}(c). This abrupt weakening marks the end of the Rydberg series in this crystal, as discussed below. Fitting the lines with asymmetric Toyozawa profiles gives linewidths of $1.01$, $0.56$, $0.49$ and $0.40~\si{\milli\electronvolt}$ for 3P to 6P. The 6P line is very clear, with an amplitude $5$ times its fit uncertainty, while the 7P amplitude is $2.8$ times its uncertainty in a fit of the 6P--7P region. We observe no discernible $nD$ exciton feature, whereas crystals obtained by oxidation of copper foils show $P$ doublets from $n=4$ and enhanced $D$ lines, both attributed to built-in electric fields~\cite{zervos2026rydberg}.

\begin{figure}[!t]
\begin{center}
  \includegraphics[width=0.9\linewidth]{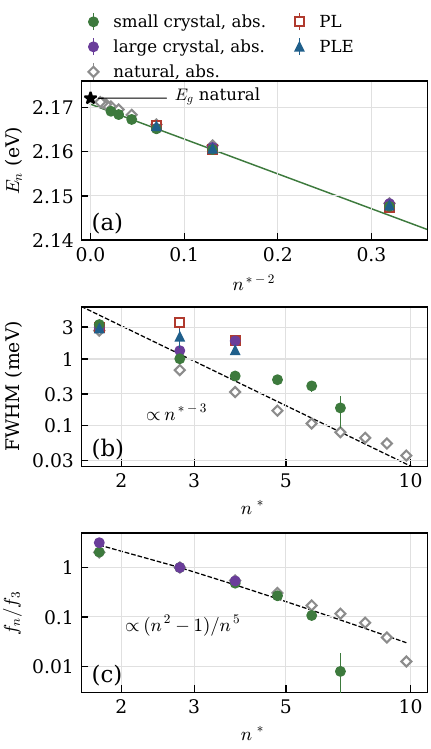}
  \vspace{-0.25cm}
  \caption{\textit{Rydberg scaling laws} of the $nP$ series, from the line fits of Fig.~\ref{fig5}(a-c), as a function of the effective quantum number $n^*=n-\delta_P$ with $\delta_P=0.23$. (a) Energies versus $n^{*-2}$. Line: Rydberg fit of the absorption lines of the small crystal, $n=3-7$. Star: band gap of natural crystals, $E_g=2.17208~\si{\electronvolt}$~\cite{heckotter2025millikelvin}. (b) Linewidths (FWHM) versus $n^*$; dashed line: $n^{*-3}$ dependence adjusted to the natural linewidths. (c) Oscillator strengths of the absorption lines, normalized to 3P of the same spectrum: integrated Toyozawa line strengths. Green and purple: absorption of the small and large crystals of Fig.~\ref{fig5}(c); open diamonds: natural Cu$_2$O, absorption. Dashed line: $(n^2-1)/n^5$ dependence of $P$ excitons, normalized at 3P. The strength of 7P is strongly reduced, marking $n_{max}=7$ in this crystal. Error bars are the fit uncertainties; most are smaller than the symbols, and the lower error bar of 7P, which extends to zero, is truncated by the logarithmic scale.}
  \label{fig6}
  \vspace{-0.5cm}
\end{center}
\end{figure}

\textbf{Scaling laws} - Figure~\ref{fig6} summarizes the energies and linewidths extracted from Fig.~\ref{fig5}, as a function of the effective quantum number $n^*=n-\delta_P$, where $\delta_P=0.23$ is the P-series quantum defect. A Rydberg fit $E_n=E_g-R_y/n^{*2}$ of the absorption lines $n=3-7$ gives $E_g=2.1707~\si{\electronvolt}$ and $R_y=79~\si{\milli\electronvolt}$. The PL and PLE signals fall on the same line, as shown in Fig.~\ref{fig6}(a). The absorption linewidths, shown in Fig.~\ref{fig6}(b), decrease from $1.0~\si{\milli\electronvolt}$ (3P) to $0.40~\si{\milli\electronvolt}$ (6P) more slowly than the $n^{*-3}$ scaling law, which indicates an additional broadening. The oscillator strengths, normalized to 3P to remove the varying absorption thickness, are shown in Fig.~\ref{fig6}(c). They follow the $(n^2-1)/n^5$ dependence expected for $P$ excitons and the values of the natural crystal up to 5P. Beyond 5P, the strength drops abruptly: 6P keeps about two thirds of the strength it has in the natural crystal ($0.11$ vs $0.17$), and 7P less than a sixth ($0.008$, at most $0.019$ within one standard deviation, vs $0.12$), consistent with the limitation of $n_{max}$ by charged defects~\cite{kruger2020interaction}. In this global fit, the width of the weak 7P line is free, which makes its strength uncertain; its detection relies on the amplitude in the fit of the 6P--7P region given above. This locates $n_{max}=7$ precisely in this crystal.

\textbf{Charged defects} - The highest observable state is set by the electric field of charged defects, which mixes and ionizes the Rydberg states~\cite{kruger2020interaction,heckotter2020experimental}. The absence of $P$ doublets and field-induced $D$ lines in our spectra excludes a homogeneous built-in field. However, the randomly oriented micro-fields of charged defects can broaden and ionize the highest states without producing distinct $D$ lines, so our observation remains compatible with an $n_{max}$ set by charged defects. In natural crystals, $n_{max}=17$ corresponds to a charged-defect density $\rho\sim 2\times 10^{10}~\si{\centi\meter^{-3}}$ and $n_{max}\lesssim 12$ to $\rho\gtrsim 2\times 10^{11}~\si{\centi\meter^{-3}}$~\cite{morin2024large,kruger2020interaction}, while the purest crystals reach $\rho\sim 10^{9}~\si{\centi\meter^{-3}}$~\cite{heckotter2020experimental}. Since the typical defect field scales as $\rho^{2/3}$ and the ionization field as $n^{-4}$, one expects $\rho\propto n_{max}^{-6}$. Extrapolating to $n_{max}=7$ gives $\rho\sim 4\times 10^{12}~\si{\centi\meter^{-3}}$. Moreover, the loss of oscillator strength towards $n_{max}$ gives a second, independent estimate. If an exciton is lost when a charge lies within the distance $r_n$ at which its field exceeds the classical ionization field of the $nP$ state, the fraction of surviving excitons is $\exp(-4\pi\rho r_n^3/3)$, with $r_n\propto n^{*2}$. The ionization field is $\sim 90~\si{\volt\per\centi\meter}$ for 6P and $\sim 50~\si{\volt\per\centi\meter}$ for 7P, giving $r_6\approx 150~\si{\nano\meter}$ and $r_7\approx 200~\si{\nano\meter}$. The strength of 6P relative to the natural crystal then gives $\rho\approx 3\times 10^{13}~\si{\centi\meter^{-3}}$, and the upper bound on the strength of 7P gives $\rho\gtrsim 4\times 10^{13}~\si{\centi\meter^{-3}}$. Therefore, both estimates indicate $\rho\sim 10^{13}~\si{\centi\meter^{-3}}$ in our best crystal, about $10^3-10^4$ times larger than in the purest natural crystals.

\textbf{Discussion} - The highest Rydberg state observed here, $n=7$ in absorption, remains below that of melt-grown~\cite{heckotter2025temperature} and float-zone~\cite{lynch2021rydberg} crystals, equals that of oxidized foils~\cite{zervos2026rydberg}, and is comparable to oxidized microcrystals and films on substrates~\cite{steinhauer2020rydberg,delange2023highly,barua2025bottom}. The strength of our hydrothermal reduction is that the crystals grow at low temperature, free of any substrate and strain, with a shape and size chosen in the synthesis and with facets that are optically flat without polishing. They are deposited onto a substrate without damage, as done here on hBN, so that transfer into an optical cavity or onto a photonic chip should require only standard dry-transfer techniques. Their thickness between parallel facets is set by the growth, in a range that is difficult to reach by thinning brittle bulk crystals. These features directly address the requirements of cavity polaritons~\cite{orfanakis2022rydberg,makhonin2024nonlinear} and of confinement on the scale of the Rydberg blockade~\cite{walther2018giant}. The crystal quality is currently limited by point defects, which a mild annealing already reduces significantly. Only a small part of the parameter space has been explored so far, including precursors and solvents, growth temperature and duration, and annealing temperature, atmosphere and cooling rate. Our crystals share the dominant $1.7~\si{\electronvolt}$ defect PL band of natural crystals, which also form at low temperature, in the oxidized zone of copper deposits, often together with native copper~\cite{anthony1997cuprite}. This is unlike the high-temperature oxidizing routes, which produce a different defect population. Low-temperature growth at low oxygen activity, by reduction or by low-temperature oxidation, may therefore be the most direct way to approach the quality of the best natural crystals. Rydberg spectroscopy itself provides a sensitive figure of merit to guide this optimization, through $n_{max}$ and the linewidth scaling.

\section{Conclusion}

In conclusion, we have demonstrated that Cu$_2$O microcrystals grown by hydrothermal reduction of Cu$^{2+}$ and annealed at $250-300~\si{\celsius}$ host yellow Rydberg excitons up to $n=7$, with a weak 7P line marking the end of the series on the best crystal. This route provides free-standing single crystals with controlled morphology, size and exposed facets, without the cutting and polishing steps required by bulk synthetic and natural crystals, and without the strain inherent to oxidation. Annealing significantly reduces the defect signatures observed in Raman spectroscopy and 1S photoluminescence, while the deep-level photoluminescence is dominated by the same band as in natural crystals. These results establish solution growth as a promising route towards shaped Rydberg-grade Cu$_2$O that can be transferred into photonic structures.

\begin{acknowledgments}
This work has been supported through the EUR grant NanoX ANR-17-EURE-0009 in the framework of the "Programme des Investissements d'Avenir", through INSA's Bourse de thèse sur Enjeux Sociétaux and through T. Boulier's Junior Professor Chair grant ANR-22-CPJ2-0092-01.
\end{acknowledgments}

\bibliographystyle{apsrev4-2}
\bibliography{biblio}

\end{document}


\title{Supplemental Material for "Rydberg excitons in shape-controlled Cu$_2$O microcrystals grown by hydrothermal reduction"}

\author{Santiago Sanchez}
\affiliation{Univ Toulouse, INSA Toulouse, CNRS, LPCNO, Toulouse, France}
\author{Poulab Chakrabarti}
\affiliation{Univ Toulouse, INSA Toulouse, CNRS, LPCNO, Toulouse, France}
\author{Xiang Long}
\affiliation{Univ Toulouse, INSA Toulouse, CNRS, LPCNO, Toulouse, France}
\affiliation{State Key Laboratory of Precision Measurement Technology and Instruments, Department of Precision Instrument, Tsinghua University, Beijing,  
China}
\author{Maxime Mauguet}
\affiliation{Univ Toulouse, INSA Toulouse, CNRS, LPCNO, Toulouse, France}
\author{Xavier Marie}
\affiliation{Univ Toulouse, INSA Toulouse, CNRS, LPCNO, Toulouse, France}
\affiliation{Institut Universitaire de France, Paris, France}
\author{Hong-Hua Fang}
\affiliation{State Key Laboratory of Precision Measurement Technology and Instruments, Department of Precision Instrument, Tsinghua University, Beijing,  
China}
\author{Lise-Marie Lacroix}
\affiliation{Univ Toulouse, INSA Toulouse, CNRS, LPCNO, Toulouse, France}
\affiliation{Institut Universitaire de France, Paris, France}
\author{Pierre Fau}
\affiliation{Univ Toulouse, INSA Toulouse, CNRS, LPCNO, Toulouse, France}
\author{Thomas Boulier}
\email{boulier@insa-toulouse.fr}
\affiliation{Univ Toulouse, INSA Toulouse, CNRS, LPCNO, Toulouse, France}

\maketitle

\section{Sample mounting}

The substrate is a $10\times10\times0.5~\si{\milli\meter}$ single-crystal sapphire plate, $c$-plane (0001), polished on both faces. It is first covered with hexagonal boron nitride (hBN) flakes. A piece of hBN crystal is placed at the edge of an adhesive tape (Scotch Magic), and the tape is folded onto itself and opened repeatedly, which leaves a dense layer of thin flakes on the tape. The tape is then pressed onto the sapphire, flakes facing down, and heated with the plate at $120~\si{\celsius}$ for $30~\si{\second}$ before being peeled off. This step is repeated until most of the plate is covered with flakes. The plate is then baked at $400~\si{\celsius}$ for $9~\si{\hour}$ to remove the residual glue.

The Cu$_2$O crystals are sprinkled onto the plate, which is then turned over and tapped to remove the crystals that do not adhere. The crystals that fall off are sprinkled again, and the cycle is repeated until enough isolated crystals adhere to the hBN flakes (see Fig.~1(c) of the main text).

\section{Processing of the white-light absorption spectra}

The white-light spectra are modulated by Fabry-Perot fringes of period $0.41~\si{\milli\electronvolt}$, produced by a window of the setup. This period is comparable to the width of the 4P to 6P lines, so that a Fourier filter would distort the lines. We therefore model the fringes as a sinusoid with slowly varying amplitude and phase, fitted together with a smooth background on the line-free parts of the spectrum, and subtract it. This reduces the fringe contribution to the noise level without affecting the lines.

For the small crystal of Fig.~5(c) of the main text, only the camera rows that image the crystal are summed, and the reference spectrum is taken on the rows that image the hBN-covered substrate in the same exposure. Including rows outside the crystal would dilute the lines without changing their significance.

\section{Facet topography}

The topography of the facets is measured on $50$ octahedra by optical profilometry (Filmetrics Profilm3D, $\times20$ objective). For each crystal, a height map is recorded inside one \{111\} facet, its mean plane is subtracted, and its two-dimensional power spectral density (PSD) is computed. The PSD is then integrated over the azimuth, which gives a one-dimensional radial PSD $P(f)$ such that the variance of the height is $\sigma^2=\int P(f)\,df$ over the measured band of spatial frequencies $f$.

\begin{figure}[t]
  \includegraphics[width=0.5\linewidth]{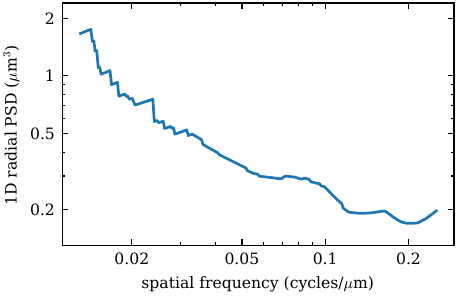}
  \caption{\textit{Facet topography} - One-dimensional radial power spectral density of the facet height, averaged over 50 octahedra with equal weight per crystal.}
  \label{figS_psd}
\end{figure}

Figure~\ref{figS_psd} shows $P(f)$ averaged over the 50 crystals, with the same weight for each crystal. The accessible band, $f\approx 0.013-0.25$ cycles/$\si{\micro\meter}$, corresponds to lateral scales of $4-80~\si{\micro\meter}$. It is limited at low frequency by the size of the facets and at high frequency by the lateral resolution of the profilometer. Over this band, $P(f)$ decreases with $f$ by about one order of magnitude. The slight rise at the highest frequencies is attributed to the resolution limit of the measurement. The height variance is therefore dominated by the longest lateral scales, i.e.\ by the overall shape of the facets, and integrating $P(f)$ gives the rms height variation of about $250~\si{\nano\meter}$ quoted in the main text. The scales relevant for optics, of the order of the wavelength in the crystal ($\lambda/n\approx 210~\si{\nano\meter}$, i.e.\ $f\approx 5$ cycles/$\si{\micro\meter}$), lie far outside this band, which is why the optical flatness of the facets is tested directly with a transmitted Gaussian mode (Fig.~3 of the main text).

\section{Temperature dependence of the defect photoluminescence}

\begin{figure}[t]
  \includegraphics[width=0.7\linewidth]{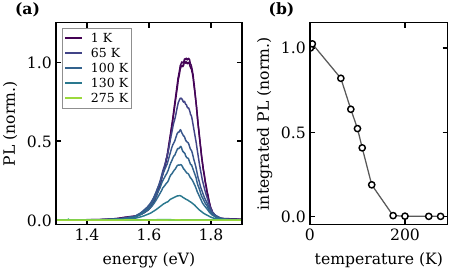}
  \caption{\textit{Temperature dependence of the defect PL} - (a) Sub-gap PL at cold-plate temperatures of $1$, $5$, $65$, $86$, $100$, $110$, $130$, $175$, $200$, $250$ and $275~\si{\kelvin}$ (dark to light), normalized to the band maximum at $1~\si{\kelvin}$. (b) PL integrated over $1.56-1.86~\si{\electronvolt}$, normalized to its value at $1~\si{\kelvin}$.}
  \label{figS_vactemp}
\end{figure}

Figure~\ref{figS_vactemp} shows the sub-gap PL of a crystal as a function of the temperature of the cold plate, from $1$ to $275~\si{\kelvin}$. At $1-5~\si{\kelvin}$, the spectrum is dominated by the band peaking near $1.72~\si{\electronvolt}$. As in Fig.~4(a) of the main text, no emission is detected near $1.35~\si{\electronvolt}$, where luminescence is usually assigned to copper vacancies~\cite{frazer2015evaluation,chang2013removal} (an assignment recently questioned~\cite{brewin2026reevaluating}), whereas this band is strong in synthetic crystals made by oxidation of copper~\cite{chang2013removal,lynch2021rydberg}. As the temperature rises, the band shifts to $1.70~\si{\electronvolt}$ and its intensity decreases: it drops by about $20\%$ at $65~\si{\kelvin}$ and $80\%$ at $130~\si{\kelvin}$, and vanishes above $175~\si{\kelvin}$. This thermal quenching is consistent with previous studies of the oxygen-vacancy emission~\cite{koirala2014relaxation}.

\section{Local temperature from the 1S line}

The crystals are held on the sapphire plate by hBN only, which leaves them mechanically free but limits their thermal contact. We measure their local temperature with the energy of the 1S orthoexciton PL line, which decreases with temperature as~\cite{kang2021temperature}
\begin{equation}
\label{eq1}
E_{1S}(T) = E_{1S}(0) - \frac{2a}{e^{\Theta/T} - 1},
\end{equation}
with $a=14.6~\si{\milli\electronvolt}$ and $\Theta=110~\si{\kelvin}$ (average of the fits of Ref.~\cite{kang2021temperature}). We take $E_{1S}(0)$ as the 1S energy measured at the lowest excitation powers, and invert Eq.~(\ref{eq1}) to obtain $T$ from the measured redshift. The shift is $20~\si{\micro\electronvolt}$ at $15~\si{\kelvin}$, $0.12~\si{\milli\electronvolt}$ at $20~\si{\kelvin}$ and $0.8~\si{\milli\electronvolt}$ at $30~\si{\kelvin}$. Below $\sim 16~\si{\kelvin}$, it is therefore smaller than our spectral resolution and the method only gives an upper bound on the temperature.

\begin{figure}[t]
  \includegraphics[width=0.9\linewidth]{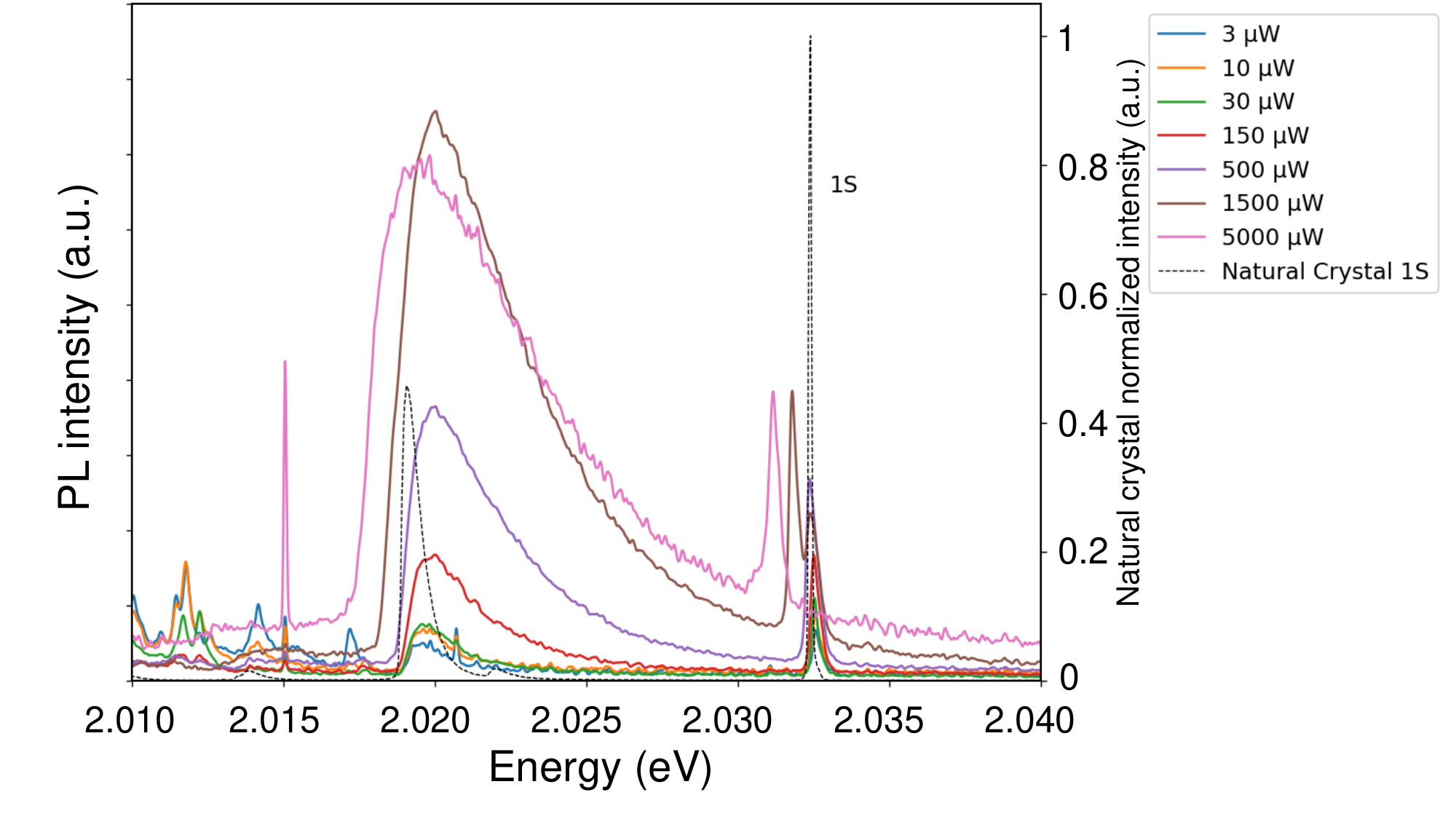}
  \caption{\textit{Power dependence of the 1S emission} - PL near the 1S orthoexciton of an annealed crystal (OA1) mounted on hBN, for $532~\si{\nano\meter}$ excitation powers from $3~\si{\micro\watt}$ to $5~\si{\milli\watt}$ (left scale). Dashed line: 1S PL of the natural reference crystal (right scale, normalized).}
  \label{figS_1Svspower}
\end{figure}

Figure~\ref{figS_1Svspower} shows the PL near the 1S line of an annealed crystal (OA1) mounted on hBN, for excitation powers from $3~\si{\micro\watt}$ to $5~\si{\milli\watt}$. The 1S line redshifts from about $150~\si{\micro\watt}$, by up to $1.4~\si{\milli\electronvolt}$ at $5~\si{\milli\watt}$. At the same time, the $\Gamma_3^-$ phonon-assisted replica grows relative to the 1S line and broadens towards high energy, as expected for a higher exciton kinetic temperature. At the highest powers, a weaker line remains at the low-power energy of the 1S, which we attribute to emission from colder regions of the probed volume. At low power, the 1S line is single at our resolution.

\begin{figure}[h!]
  \includegraphics[width=0.6\linewidth]{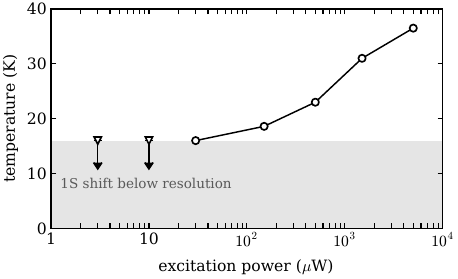}
  \caption{\textit{Local temperature versus excitation power} - Temperature of the crystal of Fig.~\ref{figS_1Svspower}, obtained from the redshift of the 1S line with Eq.~(\ref{eq1}). Gray area: the shift is below the spectral resolution, so that the points at $3$ and $10~\si{\micro\watt}$ are upper bounds.}
  \label{fig:powervstemp}
\end{figure}

Figure~\ref{fig:powervstemp} shows the resulting temperature. The crystal remains below $\sim 16~\si{\kelvin}$ up to $10~\si{\micro\watt}$, where the shift is not resolved, reaches $\sim 16~\si{\kelvin}$ at $30~\si{\micro\watt}$, at the limit of the method, and more than $30~\si{\kelvin}$ at milliwatt powers. The spectra of the main text are therefore recorded at the lowest powers compatible with the signal, except the PL of Fig.~5(a), which was recorded at milliwatt powers on another setup.

\newpage

\bibliographystyle{apsrev4-2}
\bibliography{biblio}